\documentclass[
  aps,
  prd,
  12pt,
  onecolumn,
  nofootinbib,
  superscriptaddress
]{revtex4-2}

\usepackage{bm,amsmath}
\usepackage[caption=false]{subfig}
\usepackage[colorlinks=true,linkcolor=blue,urlcolor=blue,citecolor=blue,anchorcolor=blue]{hyperref}

\usepackage{physics}
\renewcommand{\Re}{\operatorname{Re}}

\usepackage{graphicx}
\usepackage{array}

\begin{document}

\title{Assessing Subthreshold Poles from the Effective-Range Expansion in Separable Models}

\author{Zhi-Xuan Li}
\affiliation{School of Physical Sciences, University of Chinese Academy of Sciences, Beijing 100049, China}
\author{Jia-Jun Wu}%
 \affiliation{School of Physical Sciences, University of Chinese Academy of Sciences, Beijing 100049, China}
 \affiliation{South China Center for Theoretical Particle and Nuclear Physics, NSFC,
Southern Center for Nuclear-Science Theory (SCNT), Institute of Modern Physics, Chinese Academy of Sciences, Huizhou 516000, China }

\date{December 23, 2026}

\begin{abstract}
The effective-range expansion (ERE) is widely used to extract near-threshold poles from scattering data and finite-volume spectra.
We investigate what the scattering length $a$ and effective range $r$ can tell us about the reliability of subthreshold poles obtained from the $\mathcal{O}(k^2)$ ERE.
For single-channel $S$-wave scattering, we compare the ERE pole predictions with the exact pole structure of separable contact interactions, $s$-channel bare-state exchange, and their combination.
For energy-independent contact interactions, we map the regions of the $(a,r)$ plane accessible to attractive and repulsive potentials.
In regions accessible only to repulsive potentials, any bound- or virtual-state pole predicted by the ERE is spurious.
For pure bare-state exchange, different cutoffs can reproduce the same $(a,r)$ but yield different exact virtual-state pole positions.
In the combined model, a nearby zero of the scattering amplitude produces a Castillejo–Dalitz–Dyson (CDD) pole in $k\cot\delta$ that limits the convergence of the ERE without being determined by $(a,r)$.
Within a specified interaction class and parameter range, we distinguish regions where the ERE pole prediction is supported by all, some, or none of the model realizations consistent with $(a,r)$, as well as regions where the model cannot reproduce $(a,r)$ at all.
\end{abstract}

\maketitle

\section{Introduction}
\label{sec:intro}

The effective-range expansion (ERE) parametrizes low-energy elastic
$S$-wave scattering by expanding $k\cot\delta(k)$ in powers of $k^2$
about the two-body threshold~\cite{Bethe:1949yr}:
\begin{equation}
  k\cot\delta(k)
  = -\frac{1}{a} + \frac{r}{2} k^2 + \mathcal{O}(k^4),
  \label{eq:ere-definition}
\end{equation}
where $k$ is the relative momentum in the center-of-mass frame, $\delta$ is the $S$-wave phase shift, and $a$ and $r$ are the
scattering length and effective range, respectively.
In a single elastic channel, the $S$-wave amplitude is proportional to $[k\cot\delta(k)-ik]^{-1}$.
The ERE can thus be used to locate subthreshold poles of the $T$ matrix
by analytically continuing the denominator and finding its zeros.
In the $k$ plane, a bound-state pole lies on the positive imaginary axis on the physical sheet, whereas a virtual-state pole lies on the negative imaginary axis on the adjacent unphysical sheet~\cite{Matuschek:2020gqe}.

A good fit to above-threshold scattering data does not by itself ensure that poles obtained from a truncated ERE are reliable.
The convergence radius is set by the distance from threshold to the nearest singularity of $k\cot\delta$ in the complex $k^2$ plane.
A nearby left-hand cut can, therefore, limit the range of the expansion~\cite{Du:2023hlu,Du:2024gzw}.
Even within this radius, however, the omitted terms can shift a pole or lead to a pole prediction with no counterpart in the exact amplitude.
It is therefore difficult to determine from the fit alone how far below threshold the truncated ERE can be used and how large the systematic error in an extracted pole position may be.

\begin{figure}[tb]
  \centering
\includegraphics[width=0.96\columnwidth]{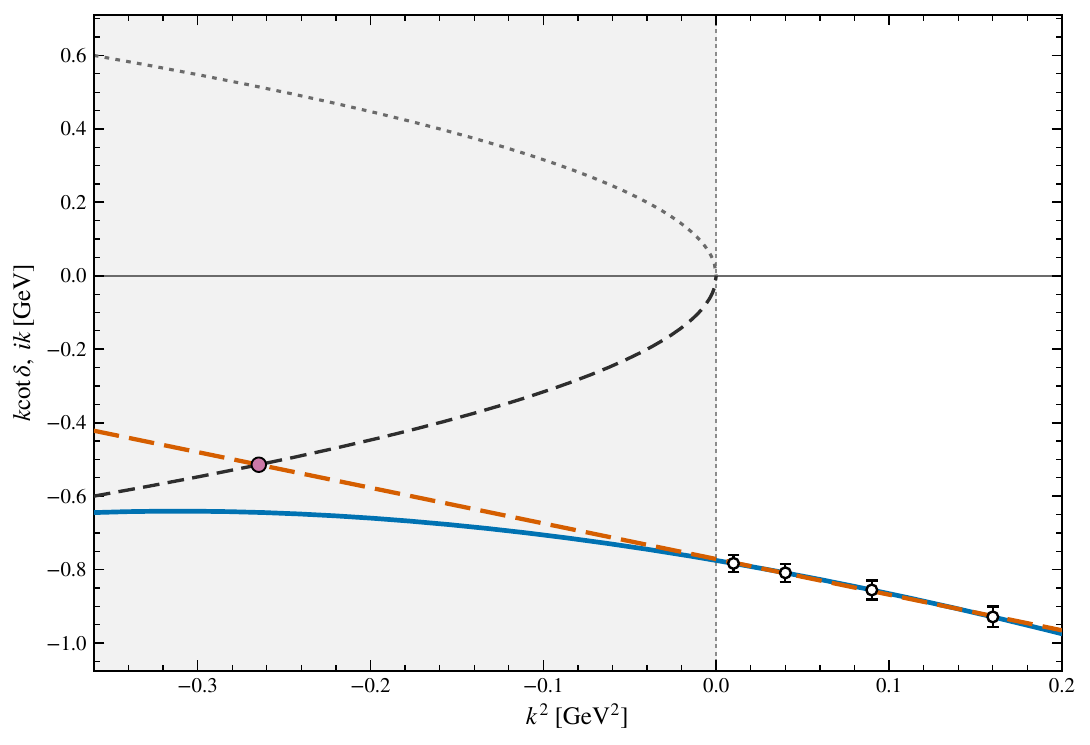}
\caption{Spurious bound-state pole from an $\mathcal{O}(k^2)$ ERE fit to a repulsive monopole interaction with relativistic kinematics, $m_1=m_2=1.0~\mathrm{GeV}$, $\Lambda=0.70~\mathrm{GeV}$, and $g=0.40~\mathrm{GeV}^{-2}$.
The solid blue curve shows the exact $k\cot\delta$, and the dashed orange line is the ERE fit to four synthetic points (open circles) with assigned relative uncertainties.
In the shaded region below threshold, the black dashed and gray dotted curves represent $ik=-\sqrt{-k^2}$ on the physical sheet and $ik=+\sqrt{-k^2}$ on the adjacent sheet, respectively.
The filled magenta circle marks the spurious bound-state pole predicted by the fit at $k^2=-0.2646~\mathrm{GeV}^2$.}
\label{fig:ere-misid}
\end{figure}

Fig.~\ref{fig:ere-misid} illustrates this problem for a repulsive separable contact interaction with a monopole form factor.
The $\mathcal{O}(k^2)$ ERE fit (orange dashed line) describes the four synthetic above-threshold points (open circles) within their error bars.
Below threshold, however, the negative fitted effective range makes the ERE curve rise as $k^2$ decreases.
The black dashed and gray dotted curves show $ik=-\sqrt{-k^2}$ on the physical sheet and $ik=+\sqrt{-k^2}$ on the adjacent sheet, respectively.
The ERE fit intersects the black dashed curve, giving a solution to $k\cot\delta-ik=0$ on the physical sheet, shown as a solid circle.
The exact curve, shown as a blue solid curve, has no corresponding intersection: the repulsive interaction supports no bound state.
The ERE pole is therefore spurious.
This example shows that a satisfactory fit above threshold can give a false bound-state signal even in the absence of a dynamical left-hand cut.

The problem is particularly relevant to lattice QCD, where scattering amplitudes are inferred from discrete finite-volume energy levels through quantization conditions~\cite{Luscher:1990ux,Briceno:2017max}.
When only a few near-threshold levels are available, fitting $a$ and $r$ provides a compact description of the data; if all those levels lie above threshold, the fit does not directly test the subthreshold amplitude.

Since $a$ and $r$ fix only the first two ERE coefficients, they do not, in general, determine the subthreshold continuation.
Without further assumptions about the interaction or additional constraints on the amplitude, they cannot provide a model-independent test of pole reliability.
Here we take a model-based approach.
For each interaction class, we determine which regions of the $(a,r)$ plane are accessible.
For energy-independent contact interactions, we also ask when $(a,r)$ distinguishes attraction from repulsion.
We then compare the poles predicted by the truncated ERE with the pole structure of the corresponding exact amplitudes, checking whether an inferred pole has an exact counterpart and, if so, whether its
sheet assignment and position are reproduced.
Our aim is to establish what qualitative guidance $(a,r)$ can provide within a specified interaction class, and where that guidance breaks down.
Related models have been studied in the context of inverse scattering~\cite{Li:2022aru}; here the focus is on what can be inferred about subthreshold poles when only the first two ERE coefficients are known.

We consider three cases.
First, for energy-independent separable contact interactions, we relate $(a,r)$ to the coupling and the threshold moments of the form factor.
For monopole, Gaussian, and multi-Gaussian profiles, we identify regions accessible only to attractive interactions, only to repulsive interactions, to both, or to neither within the models considered.
Second, we consider pure $s$-channel bare-state exchange.
Its explicit energy dependence contributes independently to $r$, leaving a continuous family of amplitudes at fixed $(a,r)$.
For a Gaussian form factor, we show that the relative error in the ERE pole momentum reaches its maximum at an endpoint of any closed interval of allowed cutoffs.
Third, in the combined contact-plus-bare-state model, we show how distinct short-range mechanisms can produce the same $(a,r)$ while giving markedly different subthreshold amplitudes.

The remainder of this paper is organized as follows.
Section~\ref{sec:kin} introduces the amplitude normalization, momentum
branches, and classification criteria.
Sections~\ref{sec:contact}, \ref{sec:bare}, and \ref{sec:mixed} analyze the energy-independent contact interaction, pure bare-state exchange, and the combined model, respectively.
Section~\ref{sec:concl} summarizes the conclusions and their implications
for assessing subthreshold poles from the ERE.

\section{Scattering conventions and assessment criteria}
\label{sec:kin}

We focus on elastic two-body scattering in a single $S$-wave channel near threshold, where $|k|\ll m_1,m_2$ justifies a nonrelativistic treatment.
In this regime, the scattering amplitude can be obtained analytically for a broad class of separable interactions, allowing a direct comparison between the exact amplitude and its low-order ERE.
For particles of masses $m_1$ and $m_2$, the reduced mass is defined by
\begin{equation}
  \mu=\frac{m_1m_2}{m_1+m_2},
  \label{eq:reduced-mass}
\end{equation}
and the center-of-mass energy is
\begin{equation}
  E=m_1+m_2+\frac{k^2}{2\mu},
  \label{eq:energy-momentum}
\end{equation}
where $k$ is the relative momentum, with $k>0$ on the physical axis above threshold and $k^2<0$ below threshold.

Let $T(k)$ denote the elastic scattering amplitude.
With the normalization factor $\mathcal N=-1/(\pi\mu)$, we define the rescaled inverse amplitude
\begin{equation}
  \widehat T^{-1}(k)
  \equiv \mathcal N T^{-1}(k)
  \equiv k\cot\delta(k)-ik,
  \label{eq:amplitude-normalization}
\end{equation}
where $\delta(k)$ is the elastic $S$-wave phase shift.
The term $-ik$ implements elastic unitarity on the physical axis, where $k\cot\delta(k)=\Re\widehat T^{-1}(k)$.
Expanding $k\cot\delta(k)$ about $k^2=0$ defines the scattering length $a$ and effective range $r$, as shown in Eq.~(\ref{eq:ere-definition}).

A pole of the scattering amplitude at $k=k_0$ satisfies
\begin{equation}
  \widehat T^{-1}(k_0)=0
  \quad\Longleftrightarrow\quad
  k_0\cot\delta(k_0)=ik_0.
  \label{eq:pole-condition}
\end{equation}
To specify the Riemann sheet for $k^2<0$, we adopt the convention
\begin{align}
    k&=+is\sqrt{-k^2}\equiv is\kappa,
  \label{eq:sheet-convention}
\end{align}
$s=\pm$ corresponds to the physical sheet (the first Riemann Sheet) and adjacent sheet (the second Riemann Sheet).
Below threshold, a real-energy pole on the physical sheet corresponds to a bound state, whereas one on the adjacent sheet corresponds to a virtual state.
In a plot of $k\cot\delta$ against $k^2$, these poles appear as intersections with the lower and upper branches of $ik$, respectively.

At fixed $(a,r)$, we first locate the bound- or virtual-state pole nearest threshold in each exact amplitude and then the nearest ERE pole on the same sheet.
A missing or spurious pole counts as a qualitative disagreement.
We assess the position error separately.

For points accessible within a specified model and parameter range, the ERE pole assignment is
(i) \emph{model-supported} if all realizations agree with it,
(ii) \emph{qualitatively unreliable} if none do, and
(iii) \emph{ambiguous} if only some do.
If no realization reproduces $(a,r)$, the point is (iv) \emph{model-inaccessible}.

With these criteria established, we first examine how tightly $(a,r)$ constrains the interaction character in an energy-independent separable contact model.

\section{Contact separable energy-independent interactions}
\label{sec:contact}

We analyze energy-independent separable contact interactions with monopole, Gaussian, and multi-Gaussian form factors.
For the decreasing profiles considered here, the quadrant $a<0$, $r<0$ is excluded, and the shape of the form factor sets an upper bound on $r/a$ for $a>0$.
The attractive and repulsive regions sometimes overlap. In the repulsive-only region with $a>0$ and $r<0$, the $\mathcal{O}(k^2)$ ERE could predict a spurious bound or virtual state.

\subsection{General ERE relations and reachability regions}
\label{subsec:contact-general}

We consider an energy-independent separable contact interaction of the form
\begin{equation}
V(p,q)=g f_\Lambda(p)f_\Lambda(q),
\label{eq:contact-potential}
\end{equation}
where the real form factor $f_\Lambda(k)$ suppresses momenta above the cutoff $\Lambda$.
The interaction is attractive for $g<0$ and repulsive for $g>0$.
The Lippmann--Schwinger equation (LSE) has the exact on-shell solution
\begin{equation}
  T=V+VGT,
  \qquad
  T(k)=\frac{f_\Lambda^2(k)}{g^{-1}-M_\Lambda(k)},
  \label{eq:contact-exact-solution}
\end{equation}
with the loop function given for real $k>0$ by
\begin{align}
    M_\Lambda(k)\equiv 2\mu\int_0^\infty q^2\,dq\,\frac{f_\Lambda^2(q)}{k^2-q^2+i\varepsilon}=2\mu\,\mathcal P\int_0^\infty q^2\,dq\,\frac{f_\Lambda^2(q)}{k^2-q^2}-i\pi\mu f_\Lambda^2(k)k .
  \label{eq:contact-loop}
\end{align}
With the normalization of Eq.~\eqref{eq:amplitude-normalization}, we obtain
\begin{align}
 -\frac{1}{\pi f_\Lambda^2(k)}\left( g^{-1}\mu^{-1}-2\,\mathcal P\int_0^\infty q^2\,dq\,\frac{f_\Lambda^2(q)}{k^2-q^2}\right)
  &=k\cot\delta(k)
  =-\frac{1}{a}+\frac{r}{2}k^2+\mathcal O(k^4),
  \label{eq:contact-inverse-amplitude}
\end{align}
where, for $f_\Lambda(0)\ne0$,
\begin{align}
    -\frac{1}{a}
    &=-\frac{1}{\pi f_\Lambda^2(0)}
    \left[g^{-1}\mu^{-1}+2\int_0^\infty dq\,f_\Lambda^2(q)\right], \label{eq:contact-unnormalized-a}\\
    \frac{r}{2}
    &=\frac{1}{\pi f_\Lambda^4(0)}
    \left.\frac{\partial f_\Lambda^2(q)}{\partial q^2}\right|_{q=0}      \left[g^{-1}\mu^{-1}+2\int_0^\infty dq\,f_\Lambda^2(q)\right]
      -\frac{2}{\pi f_\Lambda^2(0)}
      \int_0^\infty\frac{dq}{q^2}
      \bigl[f_\Lambda^2(q)-f_\Lambda^2(0)\bigr]. \label{eq:contact-unnormalized-r}
\end{align}
Appendix~\ref{app:contact-derivation} gives the derivation.

We absorb the normalization of the form factor into $g$ and take $f_\Lambda(0)=1$ and $0<f_\Lambda(q)<1$ for $q>0$.
Since $\Lambda$ sets the momentum scale of the form factor, we assume that $f_\Lambda(q)$ depends on $q$ and $\Lambda$ only through their ratio, $f_\Lambda(q)=\widetilde f(q/\Lambda)$.
The scattering length and effective range then take the form
\begin{align}
    -\frac{1}{a}
    &=-\frac{1}{\pi}
    \left[g^{-1}\mu^{-1}+\Lambda h[\widetilde{f}\,]\right],
    \label{eq:contact-general-a}\\
    \frac{r}{2}
    &=\frac{-2}{\pi\Lambda^2}
    d[\widetilde{f}\,]
    \left[g^{-1}\mu^{-1}+\Lambda h[\widetilde{f}\,]\right]
      +\frac{2x[\widetilde{f}\,]}{\pi \Lambda}.
  \label{eq:contact-general-r}
\end{align}
Here we have defined
\begin{align}
     d[\widetilde{f}\,]
    &\equiv
      -\frac{\Lambda^2}{2}\left.\frac{\partial f_\Lambda^2(q)}{\partial q^2}\right|_{q=0}=-\frac{1}{2}\left.\frac{\partial \widetilde{f}\,^2(t)}{\partial t^2}\right|_{t=0},
    \label{eq:contact-dimensional-d}
    \\
     h[\widetilde f\,]
    &\equiv \frac{2}{\Lambda}\int_0^\infty dq\,f_\Lambda^2(q)=2\int_0^\infty dt\,\widetilde f\,^2(t),
    \label{eq:contact-dimensional-h}
    \\
    x[\widetilde f\,]
    &\equiv -\Lambda \int_0^\infty\frac{dq}{q^2}
      \bigl[f_\Lambda^2(q)-1\bigr]
      =\int_0^\infty\frac{dt}{t^2}
      \bigl[1-\widetilde f\,^2(t)\bigr].
  \label{eq:contact-dimensional-x}
\end{align}
The dimensionless moments $d$, $h$, and $x$ depend only on the shape $\widetilde f$ and are independent of $\Lambda$ (Please see Appendix~\ref{app:contact-derivation}).
We suppress the argument $[\widetilde f\,]$ below.

\begin{figure}[tb]
  \centering
  \subfloat[]{\includegraphics[width=0.49\columnwidth]{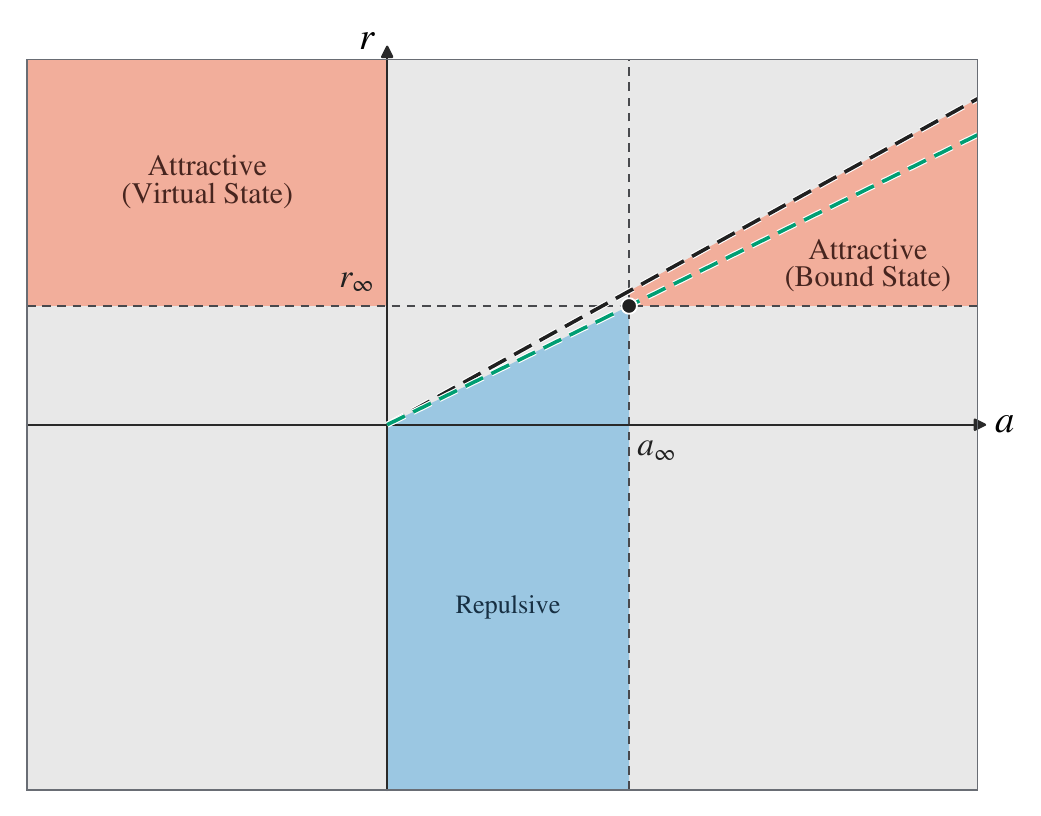}}\hfill
  \subfloat[]{\includegraphics[width=0.49\columnwidth]{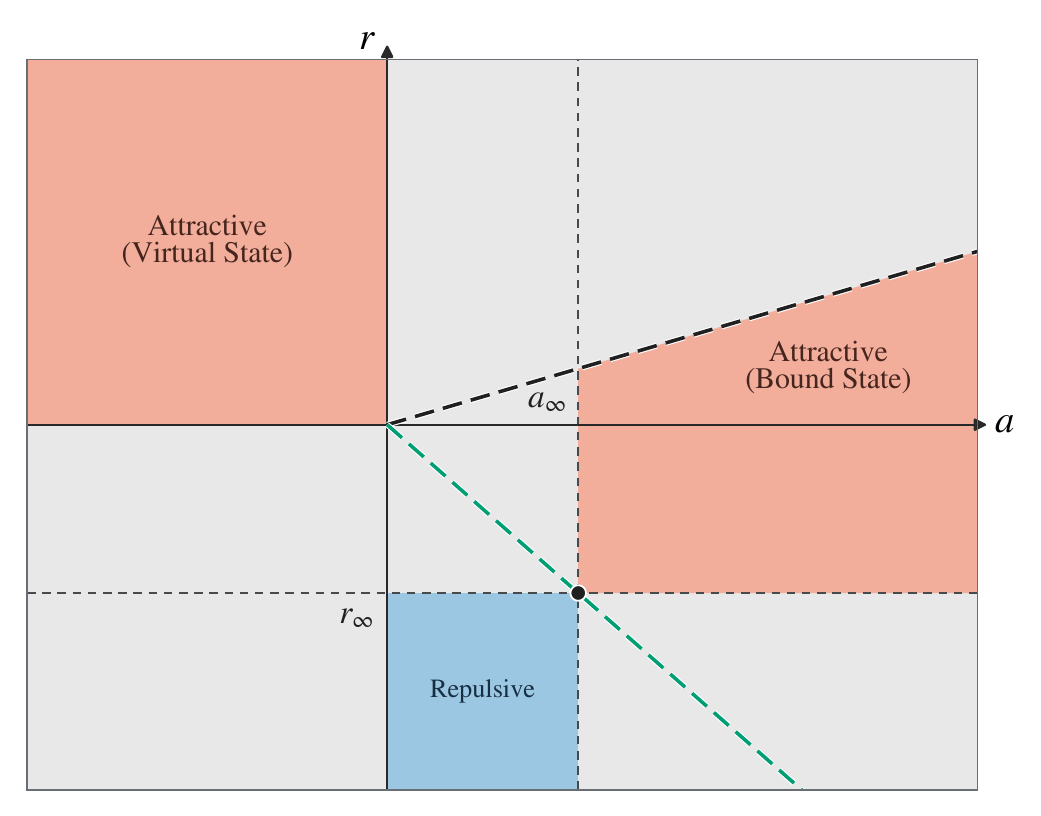}}
  \caption{Constraints on the attractive (red) and repulsive (blue) regions in the $a$--$r$ plane for (a) $r_\infty>0$ and (b) $r_\infty<0$.
The green and black dashed rays denote $r/a=r_\infty/a_\infty$ and $r/a=(r/a)_{\mathrm{max}}$, respectively.
The horizontal and vertical dashed lines intersect at $(a_\infty,r_\infty)$ (black dot) for a reference cutoff.
The gray regions are excluded by the constraints at this cutoff.}
  \label{fig:contact-regions}
\end{figure}

At fixed form factor and cutoff, Eq.~\eqref{eq:contact-general-a} determines $g$ from $a$,
\begin{equation}
  g^{-1}\mu^{-1}=\pi\left(\frac{1}{a}-\frac{1}{a_\infty}\right),
\qquad
a_\infty\equiv\lim_{g^{-1}\to0}a
  =\frac{ \pi}{\Lambda h}.
  \label{eq:contact-coupling-sign}
\end{equation}
Repulsion corresponds to $0<a<a_\infty$ and attraction to $a<0$ or $a>a_\infty$.
Fig.~\ref{fig:contact-regions} illustrates the three regions, with a virtual state on the $a<0$ branch and a bound state on the $a>a_\infty$ branch.
The corresponding infinity-coupling ($g^{-1}\to 0$) limit of the effective range follows from Eq.~\eqref{eq:contact-general-r},
\begin{equation}
  r_\infty\equiv\lim_{g^{-1}\to0}r
  =\frac{4(x-dh)}{\pi\Lambda}.
  \label{eq:contact-r-infinity}
\end{equation}
The sign of $r_\infty$ distinguishes the two cases shown in Fig.~\ref{fig:contact-regions}.
For $a<0$, the virtual-state region lies above $r=r_\infty$ when $r_\infty>0$ [panel (a)].
When $r_\infty<0$, this region extends down to $r=0$ [panel (b)], a limit reached only as $\Lambda\to\infty$.

For $0<a<a_\infty$, it is useful to consider the cutoff-independent slope
\begin{equation}
  \left.\frac{r}{a}\right|_{g^{-1}=0}
  =\frac{r_\infty}{a_\infty}
  =\frac{4(x-dh)h}{\pi^2},
  \label{eq:contact-strong-coupling-boundary}
\end{equation}
which gives the green dashed rays in Fig.~\ref{fig:contact-regions}.
For $x\leq 2dh$, as in the cases shown, repulsion requires $r<\min\{(r_\infty/a_\infty)a,\,r_\infty\}$.
The green ray sets the upper boundary in panel (a), where $r$ can have either sign. The horizontal line sets it in panel (b), where $r<r_\infty<0$.

Finally, for the attractive branch $a>a_\infty$, we seek a cutoff-independent upper bound on $r/a$.
For typical form factors $d>0$, and eliminating $g$ from Eqs.~\eqref{eq:contact-general-a} and \eqref{eq:contact-general-r} gives
\begin{equation}
  \frac{r}{a}=\frac{x^2}{\pi^2d}\left[1-\left(1-\frac{2}{a}\frac{\pi d}{x\Lambda}\right)^2\right].
  \label{eq:contact-tangent}
\end{equation}
For $a>0$, we thus have $r/a\leq x^2/(\pi^2d)\equiv(r/a)_{\mathrm{max}}$, independent of $\Lambda$.
The black dashed rays in Fig.~\ref{fig:contact-regions} show this upper bound.
For $a>a_\infty$, we also have $r>r_\infty$, so the bound-state region lies between the horizontal line $r=r_\infty$ and the black dashed ray.

In this subsection, we identify the regions of the $(a,r)$ plane
accessible to attractive and repulsive potentials.
In regions accessible only to repulsive potentials, any bound-state
or virtual-state pole predicted by the truncated ERE is spurious.
In the following subsections, we use several explicit examples to
illustrate how these regions depend on the form factor $\widetilde f$
and the cutoff scale.

\subsection{Monopole form factor with a finite-\texorpdfstring{$k^2$}{k2} pole}
\label{subsec:contact-monopole}

\begin{figure}[tb]
  \centering
\includegraphics[width=0.85\columnwidth]{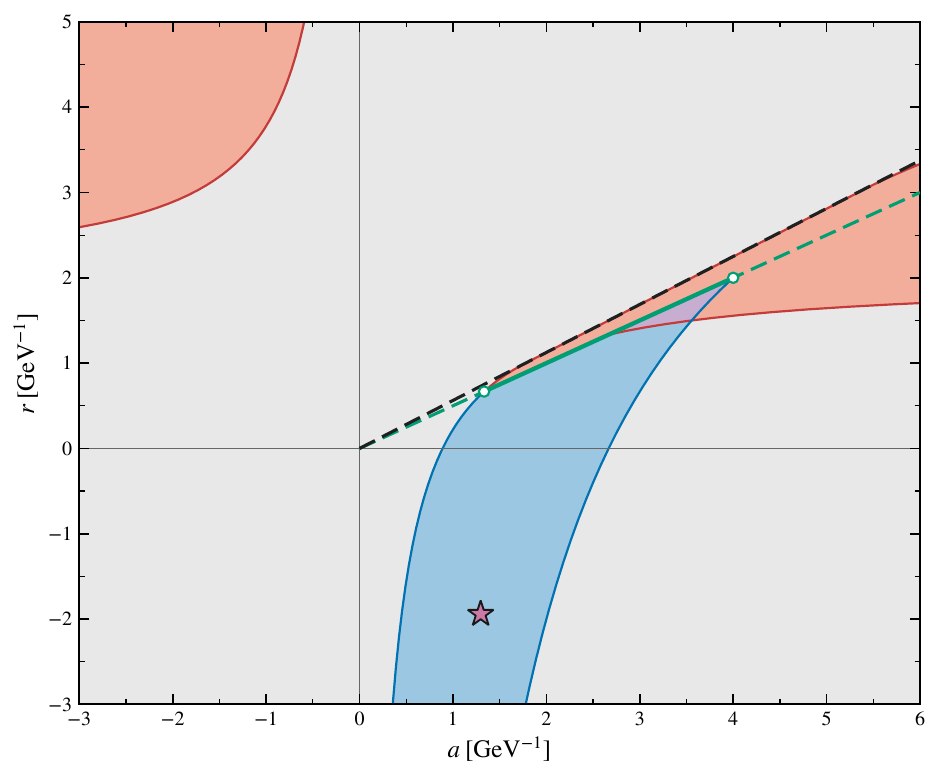}
\caption{Accessible regions in the $(a,r)$ plane for the monopole contact interaction, $0.5\leq\Lambda\leq1.5~\mathrm{GeV}$, and $\mu=0.5~\mathrm{GeV}$.
The red and blue regions are accessible only to attractive and repulsive interactions, respectively.
The purple region is accessible to both signs of $g$, while the gray region is inaccessible within the specified cutoff interval.
The green and black dashed rays denote the $g^{-1}=0$ limit, $r/a=1/2$, and the upper bound, $r/a=9/16$, respectively.
The solid green segment traces $(a_\infty,r_\infty)$ as $\Lambda$ varies over the specified interval, with the left and right open circles corresponding to $\Lambda=1.5$ and $0.5~\mathrm{GeV}$, respectively.
The magenta star marks the fitted values $(a,r)=(1.297,-1.941)~\mathrm{GeV}^{-1}$ obtained from Fig.~\ref{fig:ere-misid}.}
  \label{fig:monopole-regions}
\end{figure}

We first consider the monopole form factor
\begin{equation}
  f_\Lambda(k)=\frac{1}{1+k^2/\Lambda^2},
  \label{eq:monopole-form-factor-singularity}
\end{equation}
whose poles at $k=\pm i\Lambda$ lie outside the near-threshold region $|k^2|\ll\Lambda^2$.
Eqs.~(\ref{eq:contact-general-a},\ref{eq:contact-general-r}) give
\begin{align}
    -\frac{1}{a}
    &=-\frac{1}{\pi}
    \left(g^{-1}\mu^{-1}+\frac{\pi}{2}\Lambda\right),
    \label{eq:monopole-a}\\
    \frac{r}{2}
    &=-\frac{2g^{-1}\mu^{-1}}{\pi\Lambda^2}
      +\frac{1}{2\Lambda},
  \label{eq:monopole-r}
\end{align}
with the corresponding boundary slopes
\begin{equation}
  \frac{r_\infty}{a_\infty}
  =\frac{1}{2}=0.5,
  \qquad
  \left(\frac{r}{a}\right)_{\text{max}}=\frac{9}{16}=0.5625.
  \label{eq:monopole-boundaries}
\end{equation}
For the monopole form factor, $a_\infty=2/\Lambda$ and $r_\infty=1/\Lambda>0$, as in Fig.~\ref{fig:contact-regions}(a).
As $\Lambda$ increases, the boundary $a=a_\infty$ moves to smaller $a$.
Fig.~\ref{fig:monopole-regions} shows the regions obtained by varying $\Lambda$ from $0.5$ to $1.5~\mathrm{GeV}$ at $\mu=0.5~\mathrm{GeV}$.
In the purple region, both cutoff solutions for a given $(a,r)$ lie in this interval. The smaller cutoff gives repulsion and the larger one attraction.

In the classification of Sec.~\ref{sec:kin}, an ERE bound state in this overlap is ambiguous (iii), since only the attractive solution supports it.
The gray region is model-inaccessible (iv).
In the red region, only attraction is possible, and the ERE pole assignment is model-supported (i) if all allowed solutions give the predicted pole type.

The star in Fig.~\ref{fig:monopole-regions} marks the fit of Fig.~\ref{fig:ere-misid}. It lies in the blue region, where only repulsion is possible.
Thus, if the monopole form factor is a good approximation, any bound- or virtual-state pole inferred from the ERE in this region is spurious (ii).

\subsection{Single-Gaussian benchmark}
\label{subsec:contact-gaussian}

We next consider the single-Gaussian form factor
\begin{equation}
  f_\Lambda(k)=\exp\left(-\frac{k^2}{\Lambda^2}\right),
  \label{eq:gaussian-form-factor}
\end{equation}
which is an entire function of $k^2$ and introduces no additional finite-$k^2$ pole or cut.
It therefore provides a useful benchmark without an explicit left-hand-cut scale.

\begin{figure}[tb]
  \centering
\includegraphics[width=0.85\columnwidth]{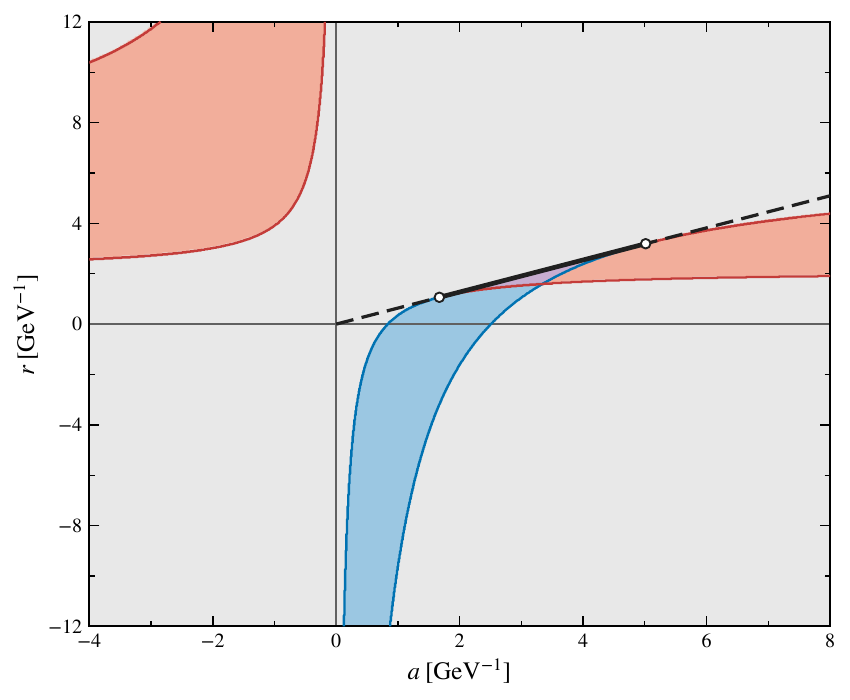}
\caption{Reachability regions of the single-Gaussian contact model in the \(a\)--\(r\) plane for \(0.5\leq\Lambda\leq1.5~\mathrm{GeV}\) and \(\mu=0.5~\mathrm{GeV}\).
The colors and line conventions are the same as in Fig.~\ref{fig:monopole-regions}. The black dashed ray lies directly on top of the green dashed ray at $r/a=2/\pi$.}
\label{fig:gauss-scan}
\end{figure}

Evaluating Eqs.~(\ref{eq:contact-general-a}, \ref{eq:contact-general-r}) yields
\begin{align}
-\frac{1}{a}&=-\frac{1}{\pi}
\left[g^{-1}\mu^{-1}+\sqrt{\frac{\pi}{2}}\,\Lambda\right],
\label{eq:gaussian-single-a}\\
\frac{r}{2}&=-\frac{2g^{-1}\mu^{-1}-\sqrt{2\pi}\,\Lambda}{\pi\Lambda^2}.
  \label{eq:gaussian-single-r}
\end{align}
The two boundary slopes coincide,
\begin{equation}
 \frac{r_\infty}{a_\infty}= \left(\frac{r}{a}\right)_{\text{max}}
  =\frac{2}{\pi}.
  \label{eq:gaussian-coincident-boundary}
\end{equation}
The green and black dashed rays therefore coincide exactly.
Repeating the scan of Fig.~\ref{fig:monopole-regions} with $0.5\leq\Lambda\leq1.5~\mathrm{GeV}$ and $\mu=0.5~\mathrm{GeV}$ gives Fig.~\ref{fig:gauss-scan}, where the attractive and repulsive regions still overlap.

\subsection{Multi-Gaussian shape dependence and the upper-bound coefficient}
\label{subsec:contact-multigaussian}

To fit a more general form factor near threshold, we extend Eq.~\eqref{eq:gaussian-form-factor} to a normalized superposition of Gaussians with different widths,
\begin{equation}
  f(k)=\sum_{n=1}^{N}c_n
  \exp\left(-\frac{\gamma_n^2 k^2}{\Lambda^2}\right),
  \qquad
  \sum_{n=1}^{N}c_n=1,
  \qquad \gamma_n>0,
  \label{eq:multigaussian-form-factor}
\end{equation}
where $\gamma_n$ are dimensionless width parameters.
Varying $N$, $c_n$, and $\gamma_n$ allows us to fit smooth short-range profiles while keeping $f$ entire in $k^2$.
This isolates the effects of the momentum dependence from those of form-factor singularities.
The resulting ERE parameters are
\begin{align}
    -\frac{1}{a}
    ={}&-\frac{1}{\pi}\left[
      g^{-1}\mu^{-1}
      +\sqrt{\pi}\Lambda
      \sum_{n,m}\frac{c_nc_m}{\sqrt{\gamma_n^2+\gamma_m^2}}
    \right],\label{eq:multigaussian-ere-a}\\
    \frac{r}{2}
    ={}&-\frac{2}{\pi\Lambda^2}
      \left(\sum_n c_n\gamma_n^2\right)g^{-1}\mu^{-1}\\
    &+\frac{2\sqrt{\pi}}{\pi\Lambda}\left[
      -\left(\sum_{n,m}
      \frac{c_nc_m}{\sqrt{\gamma_n^2+\gamma_m^2}}\right)
      \left(\sum_n c_n\gamma_n^2\right)
      +\sum_{n,m}c_nc_m\sqrt{\gamma_n^2+\gamma_m^2}
      \right].
  \label{eq:multigaussian-ere-r}
\end{align}
The coefficients $c_n$ and widths $\gamma_n$ determine the shape of
the multi-Gaussian form factor $\widetilde f$.
Since both boundary
slopes, $r_\infty/a_\infty$ and $(r/a)_{\mathrm{max}}$, depend on this shape, their values are not fixed unless these parameters are specified.
Consequently, different parameter choices can lead to different region
diagrams in the $(a,r)$ plane.
For example, suitable choices can
reproduce the pattern shown in Fig.~\ref{fig:contact-regions}(b).

\begin{figure}[tb]
  \centering
\includegraphics[width=0.85\columnwidth]{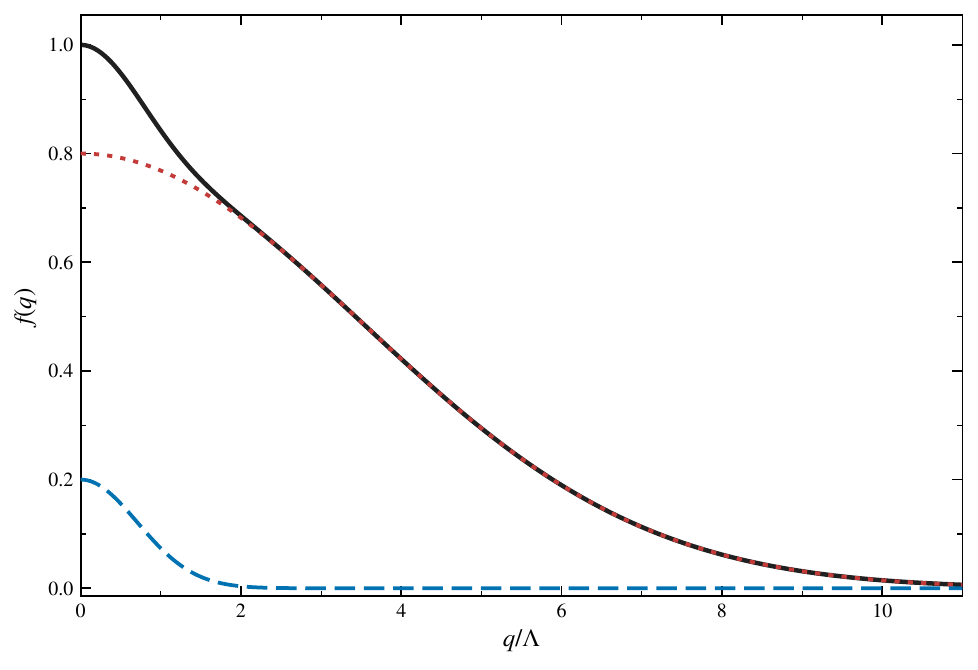}
  \caption{Double-Gaussian form factor for $c=\gamma_2=0.2$.
The black solid curve is $f(q)$. The blue dashed and red dotted curves show $c\exp(-q^2/\Lambda^2)$ and $(1-c)\exp(-\gamma_2^2q^2/\Lambda^2)$, respectively.}
  \label{fig:dg-ff}
\end{figure}

\begin{figure}[tb]
  \centering
\includegraphics[width=0.85\columnwidth]{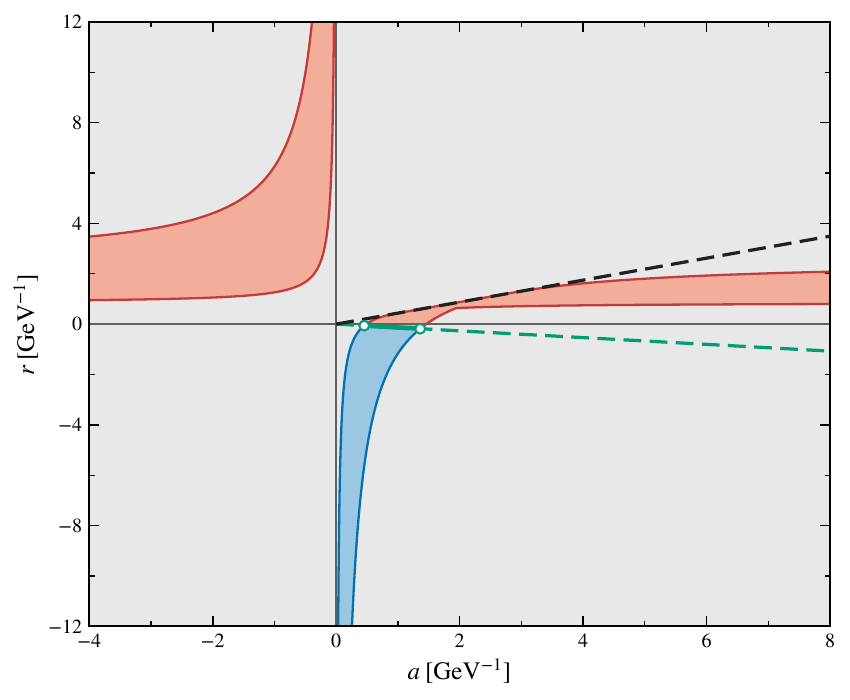}
  \caption{Reachability regions of the double-Gaussian contact model for $c=\gamma_2=0.2$, $0.5\leq\Lambda\leq1.5~\mathrm{GeV}$, and $\mu=0.5~\mathrm{GeV}$.
Red, blue, and gray denote attractive-only, repulsive-only, and inaccessible regions, respectively.
The green and black dashed rays denote $r_\infty/a_\infty=-0.134$ and $(r/a)_{\mathrm{max}}=0.436$, respectively. The solid green segment spans the cutoff interval, with open circles at its endpoints.}
\label{fig:dg-regions}
\end{figure}

As a concrete two-scale illustration, consider the double-Gaussian profile
\begin{equation}
  f(q)=c\exp\left(-\frac{q^2}{\Lambda^2}\right)
  +(1-c)\exp\left(-\frac{\gamma_2^2q^2}{\Lambda^2}\right),
  \qquad c=\gamma_2=0.2,
  \label{eq:double-gaussian-form-factor}
\end{equation}
shown in Fig.~\ref{fig:dg-ff}, where the narrower first term governs the low-momentum falloff and the broader second term controls the high-momentum tail.
Eqs.~\eqref{eq:multigaussian-ere-a}--\eqref{eq:multigaussian-ere-r} then specialize to
\begin{align}
    -\frac{1}{a}
    &=-\frac{1}{\pi}g^{-1}\mu^{-1}
      -\frac{\sqrt{2\pi}}{\pi}
      \frac{1053+40\sqrt{13}}{650}\,\Lambda,
       \label{eq:double-gaussian-a}
       \\
    \frac{r}{2}
    &=-\frac{1}{\pi}\frac{58}{125}
      \frac{g^{-1}\mu^{-1}}{\Lambda^2}
      +\frac{\sqrt{2\pi}}{\pi}
      \frac{-16887+4040\sqrt{13}}{40625}\frac{1}{\Lambda},
 \label{eq:double-gaussian-r}
\end{align}
which splits the strong-coupling and upper boundary slopes across the $a$ axis:
\begin{align}
    \frac{r_\infty}{a_\infty}    &=\frac{2}{\pi}
      \frac{1053+40\sqrt{13}}{325}
      \frac{-16887+4040\sqrt{13}}{40625}
      \simeq-0.134,\\
    \left(\frac{r}{a}\right)_{\text{max}}
    &=\frac{2546+672\sqrt{13}}{3625\pi}
      \simeq0.436.
\end{align}
For $0.5\leq\Lambda\leq1.5~\mathrm{GeV}$ and $\mu=0.5~\mathrm{GeV}$, the attractive and repulsive regions in Fig.~\ref{fig:dg-regions} separate completely, eliminating the overlap seen for a single Gaussian in Fig.~\ref{fig:gauss-scan}.

For a general multi-Gaussian form factor, Eq.~\eqref{eq:contact-tangent} gives
\begin{equation}
  \left(\frac{r}{a}\right)_{\text{max}}=\frac{1}{\pi \sum_n c_n\gamma_n^2}
\left(\sum_{n,m}c_nc_m\sqrt{\gamma_n^2+\gamma_m^2}\right)^2,
  \label{eq:multigaussian-upper-coefficient}
\end{equation}
which can be arbitrarily large when the weights have both signs.
Even for a decreasing form factor, the slopes of the individual terms at threshold can nearly cancel, driving $d$ to zero while $x$ remains finite and positive.

In Fig.~\ref{fig:dg-ff}, both Gaussians contribute to the falloff of the form factor, each on its own momentum scale.
Requiring this of every term in Eq.~\eqref{eq:multigaussian-form-factor} amounts to taking $c_n>0$.
The sum is then decreasing and convex in $k^2$, and the slopes at threshold add without cancellation.

Applying Jensen's inequality to the square root in Eq.~\eqref{eq:multigaussian-upper-coefficient} gives (Please see Appendix~\ref{app:shape-integrals})
\begin{equation}
  c_n>0,\quad \sum_n c_n=1
  \quad\Longrightarrow\quad
  0<\left(\frac{r}{a}\right)_{\mathrm{max}}\leq\frac{2}{\pi}.
  \label{eq:multigaussian-positive-bound}
\end{equation}
A single Gaussian saturates the upper bound $2/\pi$.
The lower limit $0$ can be approached with widely separated widths and suitable weights.
For a given scattering process, $a>0$ and $r/a>2/\pi$ would therefore rule out all positive-weight Gaussian superpositions within this contact model.

\section{s-channel bare-state exchange}
\label{sec:bare}

\subsection{General Form and discussion}
\label{subsec:bare-general}

\begin{figure}[tb]
  \centering
\includegraphics[width=0.66\columnwidth]{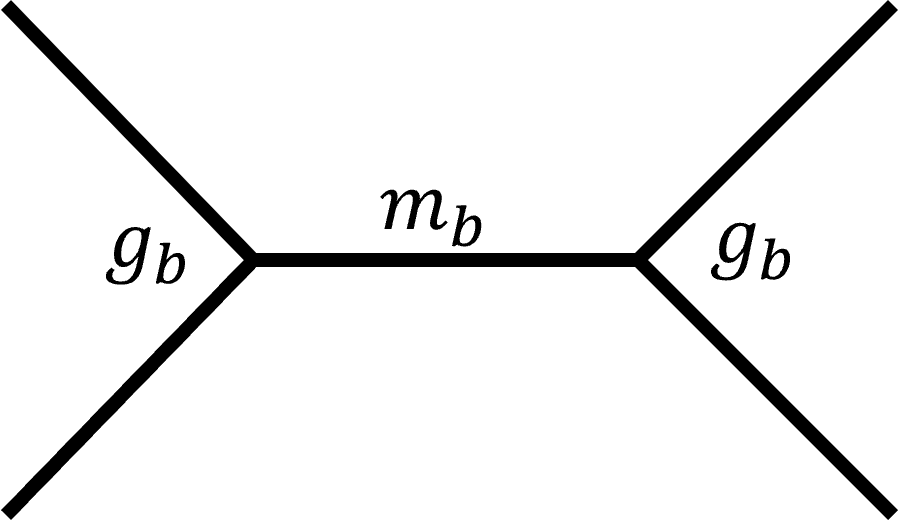}
  \caption{$s$-channel bare-state exchange in a single elastic channel. The two particles couple to the bare propagator $(E-m_b)^{-1}$ through the real coupling $g_b$.}
  \label{fig:bs-exchange}
\end{figure}

For the two-body scattering process shown in Fig.~\ref{fig:bs-exchange}, we introduce the energy dependence of $s$-channel bare-state exchange explicitly through the intermediate propagator,
\begin{equation}
V(p,q;E)=v(E)f_\Lambda(p)f_\Lambda(q),\qquad
v(E)=\frac{g_b^2}{E-m_b},
\label{eq:bare-potential}
\end{equation}
where $m_b$ is the bare mass and $g_b$ is the coupling to the two-particle channel.

The on-shell $T$ matrix and its rescaled inverse are
\begin{equation}
  T(k)=\frac{f_\Lambda^2(k)}{v^{-1}(E)-M_\Lambda(k)},
  \qquad
  \widehat T^{-1}(k)
  =-\frac{1}{\pi\mu}\bigl[v^{-1}(E)-M_\Lambda(k)\bigr]f_\Lambda^{-2}(k),
  \label{eq:bare-exact-solution}
\end{equation}
where $k$ is the on-shell relative momentum at energy $E$ and $M_\Lambda(k)$ is given by Eq.~\eqref{eq:contact-loop}.
As in Sec.~\ref{subsec:contact-general}, we take $f_\Lambda(q)=\widetilde f(q/\Lambda)$ with $f_\Lambda(0)=1$ and $0<f_\Lambda(q)<1$ for $q>0$.
Using Eq.~\eqref{eq:energy-momentum}, we can write the inverse coupling as
\begin{equation}
  v^{-1}(E)=\frac{E-m_b}{g_b^2}
  =-\frac{\delta m}{g_b^2}+\frac{k^2}{2\mu g_b^2},
  \label{eq:bare-inverse-coupling}
\end{equation}
where $\delta m=m_b-m_1-m_2$.
Matching to the ERE gives
\begin{align}
    -\frac{1}{a}
    &=-\frac{1}{\pi}
      \left[-\frac{\delta{m}}{\mu g_b^2}+\Lambda h\right],
      \label{eq:bare-general-a}\\
    \frac{r}{2}
    &=-\frac{2d}{\pi\Lambda^2}
      \left[-\frac{\delta m}{\mu g_b^2}+\Lambda h\right]
      -\frac{1}{2\pi\mu^2g_b^2}
      +\frac{2x}{\pi\Lambda}, \label{eq:bare-general-r}
\end{align}
where $d$, $h$, and $x$ are defined in Eqs.~(\ref{eq:contact-dimensional-d}--\ref{eq:contact-dimensional-x}).

Comparing with the contact interaction in Eqs.~(\ref{eq:contact-general-a},\ref{eq:contact-general-r}), we see that $-\delta m/g_b^2$ plays the role of the inverse coupling $g^{-1}$ at threshold.
The energy dependence of the bare propagator gives an additional, strictly negative contribution $-1/(\pi\mu^2g_b^2)$ to the effective range $r$.
This correspondence at threshold does not extend to the pole search, since the bare state itself can seed a pole.
For $\delta m<0$, the positive value of $-\delta m/g_b^2$ implies a repulsive effective interaction between the two particles at threshold. A bound-state pole can nevertheless arise from the bare state below threshold.

\begin{figure}[tb]
  \centering
  \includegraphics[width=0.88\columnwidth]{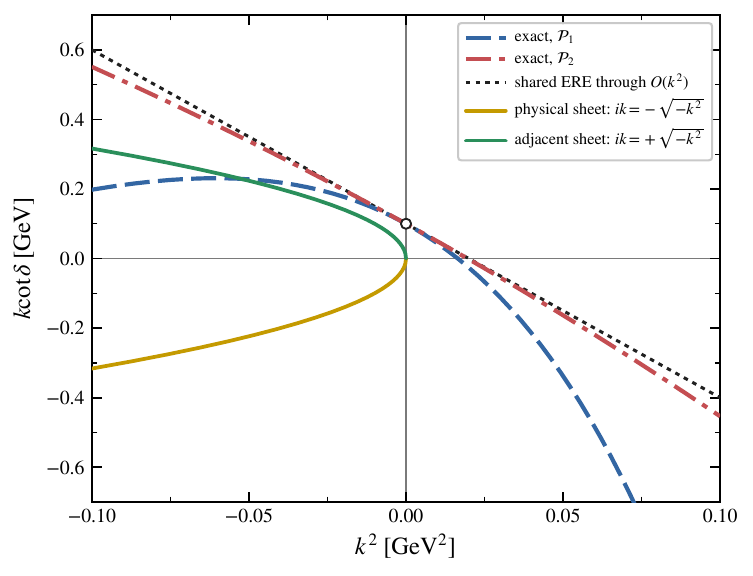}
\caption{Exact \(k\cot\delta\) for two Gaussian bare-state parameter sets sharing \(a=-10~\mathrm{GeV}^{-1}, r=-10~\mathrm{GeV}^{-1}\) at \(\mu=0.5~\mathrm{GeV}\): \(\mathcal{P}_1\equiv(g_b^2,\delta m,\Lambda)_1=(0.07080~\mathrm{GeV}^{-1},0.03331~\mathrm{GeV},0.5~\mathrm{GeV})\) (blue dashed) and \(\mathcal{P}_2\equiv(g_b^2,\delta m,\Lambda)_2=(0.10347~\mathrm{GeV}^{-1},0.11351~\mathrm{GeV},1.5~\mathrm{GeV})\) (red dash-dotted), compared with their common \(\mathcal{O}(k^2)\) ERE (black dotted).
The yellow and green solid curves denote \(ik=-\sqrt{-k^2}\) (physical sheet) and \(ik=+\sqrt{-k^2}\) (adjacent sheet), respectively.}
  \label{fig:bs-degeneracy}
\end{figure}

For a given form-factor shape, the two inputs $a$ and $r$ cannot fix all three parameters $\delta m$, $g_b$, and $\Lambda$.
We can therefore vary $\Lambda$ continuously and readjust $\delta m$ and $g_b$ to keep $(a,r)$ fixed.
The pole position can remain ambiguous even when the pole type is fixed (Sec.~\ref{sec:kin}).
For example, the two parameter sets in Fig.~\ref{fig:bs-degeneracy} give $a=r=-10~\mathrm{GeV}^{-1}$ for a Gaussian form factor.
Their $k\cot\delta$ curves have the same intercept and slope at $k^2=0$ but separate rapidly away from threshold, leading to different virtual-state pole positions.

\subsection{The Gaussian benchmark}

To illustrate what we can infer from $a$ and $r$ about the existence and position of a bound- or virtual-state pole, we take the Gaussian form factor of Eq.~(\ref{eq:gaussian-form-factor}).
Eqs.~(\ref{eq:bare-general-a},\ref{eq:bare-general-r}) reduce to
\begin{align}
    -\frac{1}{a}
    &=-\frac{1}{\pi}
      \left[-\frac{\delta m}{\mu g_b^2}
      +\sqrt{\frac{\pi}{2}}\,\Lambda\right],  \label{eq:bare-gaussian-a}\\
    \frac{r}{2}
    &=\frac{1}{\pi\Lambda^2}
      \left[\frac{2\delta m}{\mu g_b^2}
      +\sqrt{2\pi}\,\Lambda
      -\frac{\Lambda^2}{2\mu^2g_b^2}\right].
  \label{eq:bare-gaussian-r}
\end{align}
With the $\mathcal{O}(k^2)$ ERE, the pole condition in Eq.~\eqref{eq:pole-condition} gives the following equation for the subthreshold pole position,
\begin{align}
    -\frac{1}{a}-\frac{r}{2}\kappa^2+s\kappa = 0,
  \label{eq:bare-gaussian-ERE-pole}
\end{align}
where $\kappa=\sqrt{-k^2}$ and $s=\pm1$ for the first and second Riemann sheets, respectively, as defined in Eq.~(\ref{eq:sheet-convention}).

For comparison, we apply the same condition to the exact amplitude in Eq.~\eqref{eq:bare-exact-solution}. With Eqs.~(\ref{eq:bare-gaussian-a}, \ref{eq:bare-gaussian-r}), the equation for the pole position becomes
\begin{align}
 -\frac{1}{a}-\frac{r}{2}\kappa^2+s\kappa-\Delta_{\rm G}(\kappa)
  =0,\label{eq:bare-gaussian-exact}
\end{align}
where
\begin{align}
  \Delta_{\rm G}(\kappa)&=
    \frac{1}{a}\left(e^{-\frac{2\kappa^2}{\Lambda^2}}-1+\frac{2\kappa^2}{\Lambda^2}\right)
    +\frac{\kappa^2}{2\pi\mu^2 g_b^2}\left(1-e^{-\frac{2\kappa^2}{\Lambda^2}}\right)
    +\kappa\left[
\operatorname{erf}\!\left(\frac{\sqrt{2}\,\kappa}{\Lambda}\right)
      -\frac{2\sqrt{2}\,\kappa}{\sqrt{\pi}\,\Lambda}
    \right].
  \label{eq:delta}
\end{align}

We take $g_b$ to be real and nonzero throughout.
At fixed $(a,r)$, the allowed cutoffs form an interval.
For $s=\operatorname{sgn}a$, let $\kappa_0$ be the smallest positive root of Eq.~\eqref{eq:bare-gaussian-exact}.
On any subinterval $[\Lambda_1,\Lambda_2]$, $\kappa_0/\Lambda$ is maximal
at an endpoint, so it suffices to check $\kappa_0<\Lambda$ at both endpoints.

\begin{figure}[tb]
  \centering
  \subfloat[]{\includegraphics[width=0.49\columnwidth]{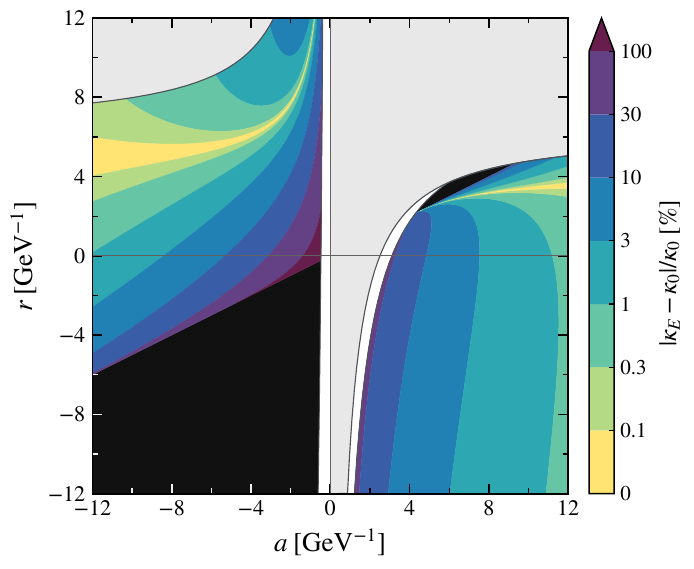}}\hfill
  \subfloat[]{\includegraphics[width=0.49\columnwidth]{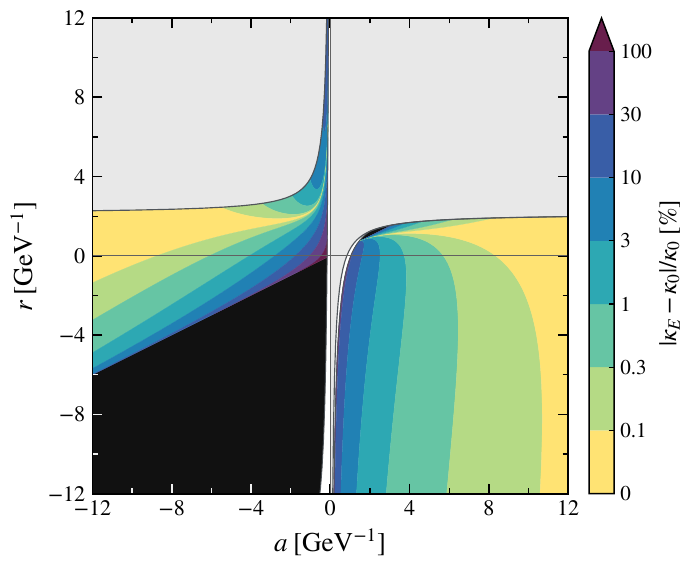}}
  \caption{Relative error \(|\kappa_E-\kappa_0|/\kappa_0\) (in percent)
  for \(s\)-channel bare-state exchange with a Gaussian form factor at
  \(\mu=0.5~\mathrm{GeV}\) and (a) \(\Lambda=0.5~\mathrm{GeV}\) or
  (b) \(\Lambda=1.5~\mathrm{GeV}\).
  We compare the exact and \(\mathcal{O}(k^2)\) effective-range expansion
  (ERE) poles nearest threshold on the physical (\(a>0\)) or adjacent
  (\(a<0\)) sheet.
  Gray marks \((a,r)\) values incompatible with \(g_b^2>0\) for any \(\delta m\).
  White denotes \(\kappa_0>\Lambda\), and black denotes \(\kappa_0\leq\Lambda\)
  with no bound- or virtual-state pole in the ERE.}
  \label{fig:bs-ratio}
\end{figure}

The ERE has a bound- or virtual-state pole on the same sheet as the exact
pole if and only if $1-2r/a\geq0$ [Eq.~\eqref{eq:bare-gaussian-ERE-pole}].
In this case, the smallest positive root $\kappa_E$ is the same throughout
the interval. The maximum relative error in the pole momentum is then
\begin{equation}
  \max_{\Lambda_1\leq\Lambda\leq\Lambda_2}
  \left|\frac{\kappa_E-\kappa_0(\Lambda)}{\kappa_0(\Lambda)}\right|
  =\max_{i=1,2}
  \left|\frac{\kappa_E-\kappa_0(\Lambda_i)}{\kappa_0(\Lambda_i)}\right|.
  \label{eq:bare-gaussian-ratio}
\end{equation}
For $r\leq0$ the error decreases with $\Lambda$. For $r>0$ it can fall
to zero and then increase (Appendix~\ref{app:bare-endpoints}).
In Fig.~\ref{fig:bs-ratio} we take $\Lambda_1=0.5~\mathrm{GeV}$ and
$\Lambda_2=1.5~\mathrm{GeV}$.

In the grey regions of Fig.~\ref{fig:bs-ratio}, the exact pole lies beyond the cutoff, $\kappa_0>\Lambda$. We regard the ERE extrapolation there as unreliable whether or not it yields a pole.
In the black regions, the exact amplitude has a pole with $\kappa_0\leq\Lambda$, but the ERE predicts no bound or virtual state.
Even below the cutoff, a pole can be too far from threshold for the truncated ERE to reproduce it.
Where both amplitudes have a pole on the same sheet, lighter colors indicate smaller relative errors in the pole momentum.

Bare state exchange has one more free parameter than the contact interaction, so $a$ and $r$ alone cannot fix the pole position.
To assess the reliability of the ERE, we must first specify the functional form of the interaction.
For a Gaussian, wherever both panels give an error at the same $(a,r)$, the larger of the two is the maximum over the cutoff interval [Eq.~\eqref{eq:bare-gaussian-ratio}].
The ERE thus locates the pole reliably throughout the interval in regions that are light in both panels.

\section{Contact plus bare-state exchange}
\label{sec:mixed}

The contact and bare-state models isolate two distinct sources of near-threshold energy dependence.
Their coexistence provides a sharper test of the inverse problem because a short-range background and an explicit propagating degree of freedom can reproduce the same threshold coefficients while differing away from threshold.
We now combine them within a single elastic channel to examine how their interference affects threshold matching and subthreshold pole continuation.

\subsection{Matrix formulation of the mixed interaction}
\label{subsec:mixed-structure}

\begin{figure}[tb]
  \centering
  \subfloat[]{\includegraphics[width=0.48\textwidth]{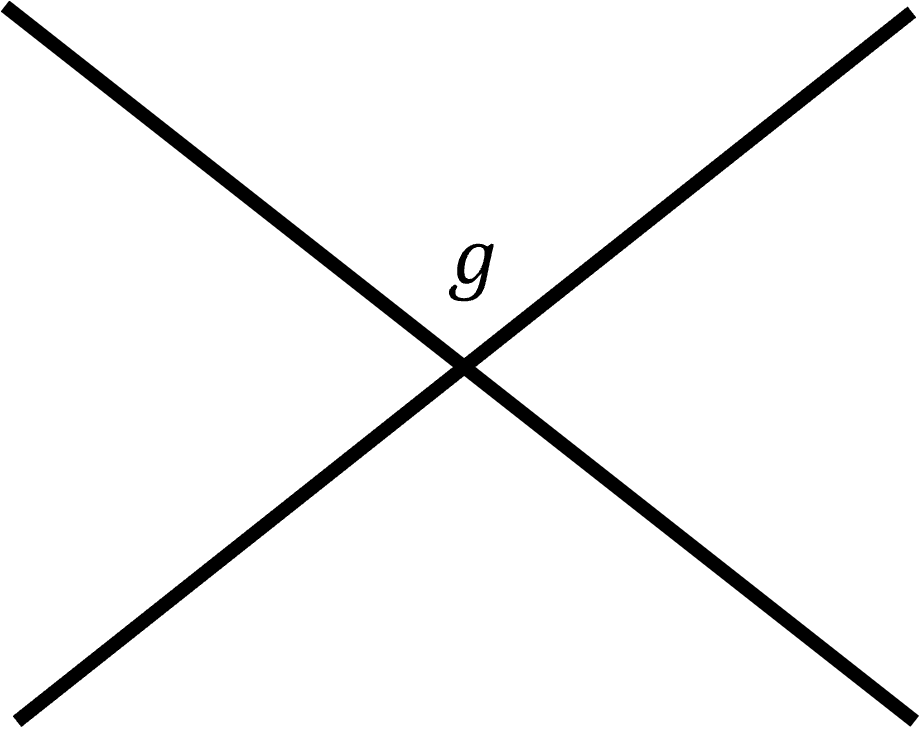}}
  \hspace{.2in}
  \subfloat[]{\includegraphics[width=0.48\textwidth]{img/fig07.png}}
  \caption{Diagrams contributing to the combined model within a single elastic channel: (a) four-point contact interaction \(g\); (b) $s$-channel bare-state exchange with vertex \(g_b\) and propagator \((E-m_b)^{-1}\).}
  \label{fig:mixed-vertices}
\end{figure}

Adding the contact and bare-state potentials coherently in the same channel yields the rank-two separable interaction (Fig.~\ref{fig:mixed-vertices})
\begin{equation}
  \begin{aligned}
    V(k,k';E)
    &=g f(k)f(k')+v(E)u(k)u(k')
      =\bm{F}(k)\widetilde V(E)\bm{F}^{T}(k'),\\
    \bm{F}(k)&=\bigl(f(k),u(k)\bigr),
    \qquad
    \widetilde V(E)=
      \begin{pmatrix}
        g&0\\
        0&v(E)
      \end{pmatrix},\\
    v(E)&=\frac{g_b^2}{E-m_b}.
  \end{aligned}
  \label{eq:mixed-potential}
\end{equation}

The contact coupling $g$ retains the sign convention of Sec.~\ref{sec:contact}, while $m_b$ and $g_b$ have the meaning introduced in Sec.~\ref{sec:bare}.
We absorb the threshold normalizations of the form factors into the couplings, so that $f(0)=u(0)=1$.
The two components of $\bm F$ label the two separable interaction structures shown in Fig.~\ref{fig:mixed-vertices}.

Iterating Eq.~\eqref{eq:mixed-potential} in the LSE gives the real $K$-matrix amplitude
\begin{equation}
  \begin{aligned}
    \mathcal K(k)
    &=\bm{F}(k)D^{-1}(k)\bm{F}^{T}(k),\\
    D(k)&=\widetilde V^{-1}(E)+\mathcal M(k^2),\\
    \mathcal M(k^2)
    &\equiv 2\mu\,\mathcal P\!\int_0^\infty dq\,
      \frac{q^2}{q^2-k^2}\bm{F}^{T}(q)\bm{F}(q)
      =
      \begin{pmatrix}
        M_{ff}(k^2)&M_{fu}(k^2)\\
        M_{fu}(k^2)&M_{uu}(k^2)
      \end{pmatrix},
  \end{aligned}
  \label{eq:mixed-kmatrix}
\end{equation}
where the off-diagonal loop $M_{fu}$ couples the two interaction mechanisms through rescattering.
For $f=f_\Lambda$ and real $k>0$, $M_{ff}(k^2)=-\Re M_\Lambda(k)$ by Eq.~\eqref{eq:contact-loop}. Below threshold we analytically continue $k\cot\delta$.
Although Eq.~\eqref{eq:mixed-kmatrix} takes a $2\times2$ matrix form, the indices $f$ and $u$ label distinct short-range mechanisms within a single scattering channel.

\subsection{Threshold expansion and ERE matching}
\label{subsec:mixed-expansion}

For $\mathcal K(0)\neq0$, we expand the $K$-matrix at threshold as
\begin{equation}
  \mathcal K(k)=A_0+A_2k^2+\mathcal O(k^4).
  \label{eq:mixed-A-coefficients}
\end{equation}
Restoring elastic unitarity via
\begin{equation}
  T^{-1}(k)=\mathcal K^{-1}(k)+i\pi\mu k,
  \qquad
  \widehat T^{-1}(k)
  =-\frac{\mathcal K^{-1}(k)}{\pi\mu}-ik,
  \label{eq:mixed-unitarity-relation}
\end{equation}
and matching to Eq.~\eqref{eq:ere-definition} relates $a$ and $r$ directly to $A_0$ and $A_2$:
\begin{equation}
  -\frac{1}{a}=-\frac{1}{\pi\mu A_0},
  \qquad
  \frac{r}{2}=\frac{A_2}{\pi\mu A_0^2}.
  \label{eq:mixed-ere-matching}
\end{equation}

Writing $M_{ij}(k^2)=M_{ij}^{(0)}+M_{ij}^{(2)}k^2+\mathcal O(k^4)$ and denoting the threshold slopes of $f(k)$ and $u(k)$ with respect to $k^2$ by $f_2$ and $u_2$, we define the threshold determinant $\Delta_0=\det D(0)$ and cofactor combinations
\begin{equation}
  \begin{aligned}
    \Delta_0&=
      \bigl(g^{-1}+M_{ff}^{(0)}\bigr)
      \bigl(-\delta m/g_b^2+M_{uu}^{(0)}\bigr)
      -\bigl(M_{fu}^{(0)}\bigr)^2,\\
    X_v&=-\delta m/g_b^2+M_{uu}^{(0)}-M_{fu}^{(0)},\\
    X_g&=g^{-1}+M_{ff}^{(0)}-M_{fu}^{(0)}.
  \end{aligned}
  \label{eq:mixed-cofactors}
\end{equation}
As derived in Appendix~\ref{app:mixed-expansion}, for $\Delta_0\neq0$ and $X_v+X_g\neq0$ the threshold coefficients take the explicit form
\begin{equation}
  \begin{aligned}
    A_0&=\frac{X_v+X_g}{\Delta_0},\\
    A_2&=\frac{1}{\Delta_0^2}\Bigl[
      2\Delta_0(X_vf_2+X_gu_2)
      -X_v^2M_{ff}^{(2)}
      -2X_vX_gM_{fu}^{(2)}\\
    &\hspace{36mm}
      -X_g^2\bigl(M_{uu}^{(2)}+(2\mu g_b^2)^{-1}\bigr)
      \Bigr].
  \end{aligned}
  \label{eq:mixed-A-explicit}
\end{equation}

Eq.~\eqref{eq:mixed-A-explicit} cleanly separates the three sources of effective-range contributions: external form-factor slopes ($f_2,u_2$), loop rescattering ($M_{ij}^{(2)}$), and the bare-state propagator ($(2\mu g_b^2)^{-1}$).
Because the interference loop $M_{fu}$ enters non-additively through $\Delta_0$, $X_v$, and $X_g$, fixing $(a,r)$ constrains only two combinations of the underlying parameters.

\subsection{Low-order degeneracy and off-threshold discrimination}
\label{subsec:mixed-degeneracy}

Even when the contact and bare-state vertices share an identical Gaussian profile,
\begin{equation}
  V(k,k';E)
  =\left[g+\frac{g_b^2}{E-m_b}\right]u(k)u(k'),
  \qquad
  u(k)=\exp\left(-\frac{k^2}{\Lambda^2}\right),
  \label{eq:mixed-shared-gaussian}
\end{equation}
the model contains four parameters $(g,g_b^2,\delta m,\Lambda)$ subject to only two $\mathcal{O}(k^2)$ ERE constraints, leaving a two-dimensional manifold of degenerate solutions at fixed $(a,r)$.
To illustrate the dramatic subthreshold consequences of this degeneracy at $\mu=0.5~\mathrm{GeV}$, consider the two parameter sets (quoted to six significant figures)
\begin{align}
    \mathcal P_1=&   (1~\mathrm{GeV}^{-2},1~\mathrm{GeV}^{-1},0.020~\mathrm{GeV},1~\mathrm{GeV}),
    \label{eq:mixed-benchmark-parameters-1}\\
    \mathcal P_2=&
    (8.960264~\mathrm{GeV}^{-2},
      0.653529~\mathrm{GeV}^{-1},    -0.015484~\mathrm{GeV},0.936246~\mathrm{GeV}),
    \label{eq:mixed-benchmark-parameters-2}
\end{align}
which yield identical scattering length and effective range,
\begin{equation}
  a_1=a_2=2.59101~\mathrm{GeV}^{-1},
  \qquad
  r_1=r_2=0.321999~\mathrm{GeV}^{-1}.
  \label{eq:mixed-shared-ere}
\end{equation}

\begin{figure}[tb]
  \centering
  \includegraphics[width=0.88\columnwidth]{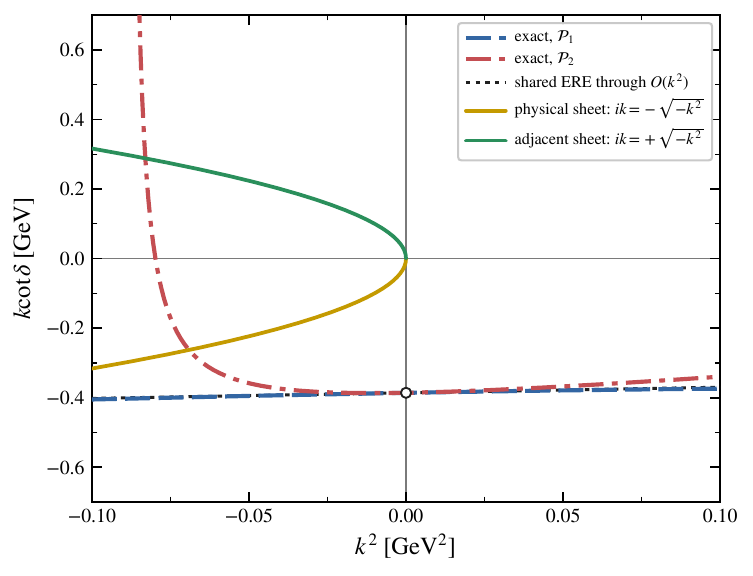}
  \caption{Exact \(k\cot\delta\) for two shared-Gaussian mixed models at \(\mu=0.5~\mathrm{GeV}\) with parameter sets \(\mathcal{P}_1\) (blue dashed) and \(\mathcal{P}_2\) (red dash-dotted) from Eqs.~\eqref{eq:mixed-benchmark-parameters-1}--\eqref{eq:mixed-benchmark-parameters-2}, compared with their common~\(\mathcal{O}(k^2)\) ERE (\(a=2.59101~\mathrm{GeV}^{-1}\), \(r=0.321999~\mathrm{GeV}^{-1}\), black dotted).
The open circle marks the common threshold intercept, while the yellow and green solid curves denote \(ik=-\sqrt{-k^2}\) (physical sheet) and \(ik=+\sqrt{-k^2}\) (adjacent sheet).}
  \label{fig:mixed-degeneracy}
\end{figure}

As shown in Fig.~\ref{fig:mixed-degeneracy}, although $\mathcal P_1$ and $\mathcal P_2$ are indistinguishable in a low-order threshold expansion, their exact $k\cot\delta$ curves diverge sharply away from $k^2=0$ (differing by $34.4~\mathrm{MeV}$ already at $k^2=0.100~\mathrm{GeV}^2$).
The rapid subthreshold divergence of $\mathcal P_2$ is driven by a cancellation between the repulsive contact term and the bare-state pole at
\begin{equation}
  g+\frac{g_b^2}{E_z-m_b}=0,
  \qquad
  k_z^2=2\mu\left(\delta m-\frac{g_b^2}{g}\right)
  \simeq-0.0884~\mathrm{GeV}^2,
  \label{eq:mixed-interaction-zero}
\end{equation}
where the effective interaction—and hence the full amplitude $T(E_z)$—vanishes.
This Castillejo--Dalitz--Dyson (CDD) zero of $T$ \cite{Castillejo:1955ed,Kamiya:2017pcq,Li:2022aru} produces a pole in $T^{-1}$ and $k\cot\delta$ at $k^2=k_z^2$.
While the CDD pole for $\mathcal P_1$ lies far below threshold at $k_z^2=-0.98~\mathrm{GeV}^2$, for $\mathcal P_2$ it sits at $k_z^2\simeq-0.0884~\mathrm{GeV}^2$, directly inside the subthreshold region of interest.
Because a polynomial ERE cannot traverse a pole of $k\cot\delta$, the $\mathcal{O}(k^2)$ extrapolation fails completely for $\mathcal P_2$.

It is instructive to contrast this CDD-induced breakdown with that caused by long-range exchange \cite{Du:2024gzw}.
Both mechanisms limit the radius of convergence of the threshold Taylor series, but through distinct analytic structures: long-range exchange introduces a left-hand branch cut, whereas interference between short-range contact and bare-state mechanisms generates an isolated CDD pole in $k\cot\delta$.
In either case, matching $(a,r)$ alone cannot detect the presence of the nearby singularity; additional off-threshold energy levels or higher-order shape parameters are required to lift the degeneracy.
Notably, this breakdown occurs even in the minimal limit where the contact and bare-state vertices share an identical Gaussian profile ($f=u$).
Allowing independent momentum profiles $f\neq u$ activates the off-diagonal rescattering loop in Eq.~\eqref{eq:mixed-kmatrix} and further enlarges the degeneracy manifold.
Resolving this ambiguity requires either off-threshold energy levels or explicit pole-aware parametrizations that go beyond the leading threshold parameters $(a,r)$.

\section{Conclusions}
\label{sec:concl}

The ERE is widely used to describe
near-threshold hadron scattering, particularly in lattice QCD.
A good fit above threshold, however, does not guarantee that the poles
obtained by continuing a truncated ERE below threshold are reliable.
Using exactly solvable separable interactions, we compare the bound-
and virtual-state poles predicted by the $\mathcal{O}(k^2)$ ERE with
those of the exact amplitudes.
We find that the scattering length $a$ and effective range $r$ alone
do not determine the subthreshold pole structure, although they can help
assess pole reliability within a specified interaction class.

For energy-independent contact interactions, we map the regions of
the $(a,r)$ plane accessible to attractive and repulsive potentials
for several form factors.
In a region accessible only to purely repulsive potentials, any
bound-state pole predicted by the truncated ERE is spurious.
For pure $s$-channel bare-state exchange, fixing $(a,r)$ still leaves
the cutoff free.
Scanning over its allowed range lets us compare the exact and ERE
poles and test the sensitivity of the pole type and position to
the cutoff.
When contact and bare-state interactions coexist, the ambiguity is
greater: even with a common Gaussian form factor, the same $(a,r)$
can correspond to markedly different subthreshold amplitudes, for
example in the presence of a nearby CDD zero of the scattering amplitude.

These results suggest a two-step procedure for interpreting
near-threshold scattering data, including those obtained from lattice QCD.
First, the fitted $(a,r)$, together with their joint uncertainties,
can be compared with the reachability regions of a specified contact model.
If the fitted region is accessible only to purely repulsive potentials,
a bound-state pole predicted by the truncated ERE must be spurious
within that model class.
If both attractive and repulsive interactions can reproduce the fitted
values, $(a,r)$ alone does not distinguish the two.
If the fitted region is inaccessible, the comparison rules out the
specified contact model, but does not by itself invalidate the ERE
pole assignment.

Second, within the model classes compatible with the data, one can vary the parameters not fixed by $(a,r)$, such as the cutoff in the bare-state model, and compare the exact poles with those predicted by the truncated ERE.
The relevant checks are whether a corresponding pole exists, whether it lies on the same sheet, and how much its position varies over the allowed parameter range.
A negative effective range is a reason to perform these checks, not a criterion for rejecting the pole.
If the pole assignment changes across the allowed parameter range, additional information is needed, for example from finite-volume levels that probe a wider energy range or directly constrain the subthreshold
amplitude.
If independent evidence indicates that a CDD pole in $k\cot\delta$ or a left-hand cut lies near the continuation region, the amplitude should be parametrized to account for that analytic structure explicitly rather than extrapolated with a low-order polynomial ERE.

\begin{acknowledgments}
This work is supported by the National Natural Science Foundation of China Grants No.12221005 and 12647103, and the Chinese Academy of Sciences under Grant No. YSBR-101, and the National Key Research and Development Program of China under Contract No. 2025YFA1613900.

\end{acknowledgments}

\appendix

\section{Normalization, loop integrals, and the general contact ERE}
\label{app:contact-derivation}

To obtain the contact matching without fixing the form-factor normalization, we expand Eq.~\eqref{eq:contact-inverse-amplitude} for $f(0)\neq0$.
For a real form factor regular in $k^2$ at threshold and decreasing sufficiently rapidly at large momentum, write
\begin{equation}
  \begin{aligned}
    \Re M(k)&=I^{(0)}[f]+I^{(2)}[f]k^2+\mathcal O(k^4),\\
    f^{-2}(k)&=C^{(0)}[f]+C^{(2)}[f]k^2+\mathcal O(k^4).
  \end{aligned}
  \label{eq:app-contact-threshold-series}
\end{equation}
The coefficients are the convergent moments
\begin{equation}
  \begin{aligned}
    I^{(0)}[f]&=-2\mu\int_0^\infty dq\,f^2(q),\\
    I^{(2)}[f]&=-2\mu\int_0^\infty\frac{dq}{q^2}
      \bigl[f^2(q)-f^2(0)\bigr],\\
    C^{(0)}[f]&=f^{-2}(0),\\
    C^{(2)}[f]&=-f^{-4}(0)
      \left.\frac{\partial f^2(k)}{\partial k^2}\right|_{k=0}.
  \end{aligned}
  \label{eq:app-contact-threshold-moments}
\end{equation}
The subtraction in $I^{(2)}$ uses $\mathcal P\int_0^\infty dq/(q^2-k^2)=0$ for $k>0$ before expanding at threshold, avoiding the apparent infrared divergence of an unsubtracted integrand expansion.

Matching the real inverse amplitude then gives
\begin{equation}
  \begin{aligned}
    -\frac{1}{a}
    ={}&-\frac{f^{-2}(0)}{\pi}
      \left[g^{-1}\mu^{-1}
      +2\int_0^\infty dq\,f^2(q)\right],\\
    \frac{r}{2}
    ={}&\frac{f^{-4}(0)}{\pi}
      \left[g^{-1}\mu^{-1}
      +2\int_0^\infty dq\,f^2(q)\right]
      \left.\frac{\partial f^2(k)}{\partial k^2}\right|_{k=0}\\
    &-\frac{2}{\pi}\int_0^\infty\frac{dq}{q^2}
      \left[f^{-2}(0)f^2(q)-1\right].
  \end{aligned}
  \label{eq:app-contact-arbitrary-normalization}
\end{equation}
Rescaling $f\to\alpha f$ and $g\to g/\alpha^2$ leaves both the potential and these coefficients unchanged.
We may therefore set $f_\Lambda(0)=1$ without changing the interaction. The general result~\eqref{eq:app-contact-arbitrary-normalization}, given in Eqs.~\eqref{eq:contact-unnormalized-a} and \eqref{eq:contact-unnormalized-r}, then reduces to Eqs.~\eqref{eq:contact-general-a} and \eqref{eq:contact-general-r}.

To determine the cutoff dependence of the moments, we replace $\Lambda$ by $\lambda\Lambda$ in Eqs.~\eqref{eq:contact-dimensional-d}--\eqref{eq:contact-dimensional-x} and set $q=\lambda p$.
For a fixed shape $f_\Lambda(q)=\widetilde f(q/\Lambda)$, the scaling relation
\begin{equation}
  f_{\lambda\Lambda}(\lambda p)=f_\Lambda(p),\qquad \lambda>0,
\end{equation}
then gives
\begin{equation}
  \begin{aligned}
    \left.h[\widetilde f\,]\right|_{\Lambda\to\lambda\Lambda}
      &=\frac{2}{\lambda\Lambda}\int_0^\infty dq\, f_{\lambda\Lambda}^2(q)
      &&=\frac{2\lambda}{\lambda\Lambda}\int_0^\infty dp\,f_\Lambda^2(p)
      &&=h[\widetilde f\,],\\
    \left.d[\widetilde f\,]\right|_{\Lambda\to\lambda\Lambda}
      &=-\frac{(\lambda\Lambda)^2}{2}
        \left.\frac{\partial f_{\lambda\Lambda}^2(q)}{\partial q^2}\right|_{q=0}
      &&=-\frac{(\lambda\Lambda)^2}{2\lambda^2}
        \left.\frac{\partial f_\Lambda^2(p)}{\partial p^2}\right|_{p=0}
      &&=d[\widetilde f\,],\\
    \left.x[\widetilde f\,]\right|_{\Lambda\to\lambda\Lambda}
      &=-\lambda\Lambda\int_0^\infty\frac{dq}{q^2}\bigl[f_{\lambda\Lambda}^2(q)-1\bigr]
      &&=-\frac{\lambda\Lambda}{\lambda}
        \int_0^\infty\frac{dp}{p^2}\bigl[f_\Lambda^2(p)-1\bigr]
      &&=x[\widetilde f\,].
  \end{aligned}
  \label{eq:app-contact-moment-scaling}
\end{equation}
Since $\lambda>0$ is arbitrary, the moments $d$, $h$, and $x$ defined in Eqs.~\eqref{eq:contact-dimensional-d}--\eqref{eq:contact-dimensional-x} are independent of $\Lambda$ for a fixed shape $\widetilde f$.

\section{Specific form factors and the model upper bound}
\label{app:shape-integrals}

The moments in Eqs.~\eqref{eq:contact-dimensional-d}--\eqref{eq:contact-dimensional-x} determine how the boundaries in the $(a,r)$ plane depend on the shape of the form factor.
For the normalized multi-Gaussian form factor of Eq.~\eqref{eq:multigaussian-form-factor}, we evaluate the derivative and the two integrals term by term to obtain
\begin{equation}
  \begin{aligned}
    d&=\sum_n c_n\gamma_n^2,\\
    h&=\sqrt{\pi}\sum_{n,m}\frac{c_nc_m}{\sqrt{\gamma_n^2+\gamma_m^2}},\\
    x&=\sqrt{\pi}\sum_{n,m}c_nc_m\sqrt{\gamma_n^2+\gamma_m^2}.
  \end{aligned}
  \label{eq:app-multigaussian-dimensional-moments}
\end{equation}
Setting $N=c_1=\gamma_1=1$ gives Eqs.~\eqref{eq:gaussian-single-a} and \eqref{eq:gaussian-single-r}.
For $N=2$ and $(c_1,c_2,\gamma_1,\gamma_2)=(0.2,0.8,1,0.2)$, we recover Eqs.~\eqref{eq:double-gaussian-a} and \eqref{eq:double-gaussian-r}.

The monopole results in Eqs.~\eqref{eq:monopole-a}--\eqref{eq:monopole-boundaries} follow from Eq.~\eqref{eq:monopole-form-factor-singularity} with
\begin{equation}
  d=1,\qquad h=\frac{\pi}{2},\qquad x=\frac{3\pi}{4}.
  \label{eq:app-monopole-moments}
\end{equation}

For the decreasing profiles of Sec.~\ref{sec:contact}, a nonzero slope in $k^2$ at threshold implies $d>0$.
Eliminating $g$ from Eqs.~\eqref{eq:contact-general-a} and \eqref{eq:contact-general-r} and completing the square gives
\begin{equation}
  \frac{r}{a}=\frac{x^2}{\pi^2 d}
    -\left(\frac{2\sqrt d}{a\Lambda}
    -\frac{x}{\pi\sqrt d}\right)^2,
  \label{eq:app-contact-upper-bound-square}
\end{equation}
Since $x>0$ by Eq.~\eqref{eq:contact-dimensional-x}, the square can vanish at a positive cutoff for $a>0$, establishing the upper boundary $r/a=x^2/(\pi^2d)$ in Eq.~\eqref{eq:contact-tangent}.

To see why signed weights allow arbitrarily large values of $(r/a)_{\mathrm{max}}$, take $N=2$ and $\Delta_\gamma=\gamma_2^2-\gamma_1^2>0$.
Choose $c_2=-\gamma_1^2/\Delta_\gamma+\eta$ and $c_1=1-c_2$, with $0<\eta<\gamma_1^2/\Delta_\gamma$.
For $t=q/\Lambda$,
\begin{equation}
  -\frac{\mathrm d\widetilde f(t)}{\mathrm d(t^2)}
  = e^{-\gamma_1^2t^2}
    \left[\eta\Delta_\gamma+
    |c_2|\gamma_2^2\bigl(1-e^{-\Delta_\gamma t^2}\bigr)\right]>0.
  \label{eq:app-signed-profile-monotonicity}
\end{equation}
The profile decreases from 1 to 0 even at $\eta=0$, so $x$ approaches a positive limit as $d=\eta\Delta_\gamma$ tends to zero. Hence
\begin{equation}
  \left(\frac{r}{a}\right)_{\mathrm{max}}
  =\frac{x^2}{\pi^2\eta\Delta_\gamma}\longrightarrow+\infty
  \qquad(\eta\to0^+).
  \label{eq:app-signed-unbounded-coefficient}
\end{equation}

For $c_n>0$ and $\sum_n c_n=1$, Jensen's inequality gives
\begin{equation}
  \begin{aligned}
    \frac{x}{\sqrt{\pi}}
      &\leq\sqrt{\sum_{n,m}c_nc_m(\gamma_n^2+\gamma_m^2)}
       =\sqrt{2d},\\
    0<\left(\frac{r}{a}\right)_{\mathrm{max}}
      &=\frac{x^2}{\pi^2d}\leq\frac{2}{\pi}.
  \end{aligned}
  \label{eq:app-positive-weight-bound}
\end{equation}
The upper bound is attained when all widths coincide, giving a single Gaussian.
The lower limit is approached, for example, along the sequence
\begin{equation}
  \begin{aligned}
    c_1&=1-\epsilon,\quad c_2=\epsilon,
    &\gamma_1&=\epsilon^2,\quad\gamma_2=1,\\
    d&\simeq\epsilon,
    &x&\simeq2\sqrt{\pi}\,\epsilon,\\
    \left(\frac{r}{a}\right)_{\mathrm{max}}&\simeq\frac{4\epsilon}{\pi}\to0
    &&(\epsilon\to0^+).
  \end{aligned}
  \label{eq:app-positive-lower-sequence}
\end{equation}

\section{Endpoint bounds for Gaussian bare-state exchange}
\label{app:bare-endpoints}

Eliminating $\delta m$ from Eqs.~\eqref{eq:bare-gaussian-a} and
\eqref{eq:bare-gaussian-r}, we can write the requirement $g_b^2>0$ as
\begin{equation}
  \frac{1}{\pi\mu^2g_b^2}
  =\frac{4}{\Lambda}\sqrt{\frac{2}{\pi}}-\frac{4}{a\Lambda^2}-r>0.
  \label{eq:app-bare-coupling}
\end{equation}
At fixed $(a,r)$, the right-hand side is concave in $1/\Lambda$ for $a>0$
and increasing for $a<0$. Hence the allowed cutoffs, if any, form a single
interval. Choose any $[\Lambda_1,\Lambda_2]$ within it.

For $\kappa>0$, Eqs.~\eqref{eq:bare-gaussian-exact} and \eqref{eq:delta} yield
\begin{align}
  \widehat T^{-1}(is\kappa;\Lambda)
  &=\left(-\frac{1}{a}+\frac{\kappa^2}{2\pi\mu^2g_b^2}\right)
    e^{-2\kappa^2/\Lambda^2}
    +\kappa\left[s-\operatorname{erf}\!\left(\frac{\sqrt{2}\kappa}{\Lambda}\right)\right],\notag\\
  \partial_\Lambda\widehat T^{-1}(is\kappa;\Lambda)
  &=-\partial_\Lambda\Delta_{\rm G}(\kappa)
   =\frac{2\kappa^4e^{-2\kappa^2/\Lambda^2}}{\pi\mu^2g_b^2\Lambda^3}>0.
  \label{eq:app-bare-derivative}
\end{align}
Thus the $k^4$ coefficient of $k\cot\delta$ increases with $\Lambda$.
The inverse amplitude starts at $-1/a$ and has sign $s$ at large $\kappa$.
Since the $s=+1$ value exceeds the $s=-1$ value by $2\kappa$,
the first zero lies on the sheet $s=\operatorname{sgn}a$.
By Eq.~\eqref{eq:app-bare-derivative}, $\kappa_0$ decreases with $\Lambda$
for $a>0$ and increases for $a<0$.

For $a>0$, $\kappa_0/\Lambda$ decreases with $\Lambda$.
For $a<0$, Eq.~\eqref{eq:app-bare-coupling} allows every cutoff in $(0,\Lambda_2]$.
Set $t=\max_{i=1,2}\{\kappa_0(\Lambda_i)/\Lambda_i\}$.
At $\kappa=\kappa_0(\Lambda_i)$, we have $\kappa/t\leq\Lambda_i$ and
hence $\widehat T^{-1}(-i\kappa;\kappa/t)\leq0$ by Eq.~\eqref{eq:app-bare-derivative}.
Along $\Lambda=\kappa/t$, the scaled inverse amplitude satisfies
\begin{equation}
  \frac{\mathrm d^2}{\mathrm d\kappa^2}
  \left[\frac{\widehat T^{-1}(-i\kappa;\kappa/t)}{\kappa}\right]
  =\frac{2(1+2t^2)e^{-2t^2}}{|a|\kappa^3}>0.
  \label{eq:app-bare-convexity}
\end{equation}
By convexity, $\widehat T^{-1}(-i\kappa_0;\kappa_0/t)\leq0
=\widehat T^{-1}(-i\kappa_0;\Lambda)$ for every $\kappa_0$ between
the endpoint roots. By Eq.~\eqref{eq:app-bare-derivative},
$\kappa_0(\Lambda)/\Lambda\leq t$.

At fixed $(a,r)$, neither Eq.~\eqref{eq:bare-gaussian-ERE-pole} nor the
sheet $s=\operatorname{sgn}a$ depends on $\Lambda$. Thus a bound- or
virtual-state pole of the ERE on this sheet at either endpoint persists
at the same position throughout the interval. Such a pole exists if and
only if $1-2r/a\geq0$, and the smallest positive root is
$\kappa_E=2/\bigl[|a|(1+\sqrt{1-2r/a})\bigr]$.

Since $\kappa_E$ is fixed, $s(\kappa_E/\kappa_0-1)$ increases with
$\Lambda$ for either sign of $a$. It therefore lies between its endpoint
values, so
\begin{equation}
  \left|\frac{\kappa_E}{\kappa_0(\Lambda)}-1\right|
  \leq \max_{i=1,2}
  \left|\frac{\kappa_E}{\kappa_0(\Lambda_i)}-1\right|.
  \label{eq:app-bare-error}
\end{equation}
Equality holds at an endpoint, which proves Eq.~\eqref{eq:bare-gaussian-ratio}.

For $r\leq0$, the allowed interval extends to infinity and
$\Delta_{\rm G}$ decreases to zero. The exact inverse amplitude therefore
lies below its ERE, so $s(\kappa_E/\kappa_0-1)<0$ and the error decreases.
For $r>0$ the sign can change, as it does for $(a,r)=(4,1.5)~\mathrm{GeV}^{-1}$ between $\Lambda=0.5$ and $1.5~\mathrm{GeV}$.

\section{Matrix expansion for contact plus bare-state exchange}
\label{app:mixed-expansion}

To extract the threshold coefficients of the mixed model, expand the principal-value amplitude in Eq.~\eqref{eq:mixed-kmatrix} before taking its reciprocal.
With $f(0)=u(0)=1$, write
\begin{equation}
  \begin{aligned}
    \bm F(k)&=(1,1)+(f_2,u_2)k^2+\mathcal O(k^4),\\
    D(k)&=D_0+D_2k^2+\mathcal O(k^4),\\
    M_{ij}(k^2)&=M_{ij}^{(0)}+M_{ij}^{(2)}k^2+\mathcal O(k^4).
  \end{aligned}
  \label{eq:app-mixed-threshold-expansions}
\end{equation}
The same subtraction as in Appendix~\ref{app:contact-derivation}, with $F_f=f$ and $F_u=u$, gives
\begin{equation}
  \begin{aligned}
    M_{ij}^{(0)}
    &=2\mu\int_0^\infty dq\,F_i(q)F_j(q),\\
    M_{ij}^{(2)}
    &=2\mu\int_0^\infty\frac{dq}{q^2}
      \bigl[F_i(q)F_j(q)-1\bigr],
    \qquad i,j\in\{f,u\}.
  \end{aligned}
  \label{eq:app-mixed-loop-moments}
\end{equation}
The denominator $q^2-k^2$ in Eq.~\eqref{eq:mixed-kmatrix} fixes the signs, so that $M_{ff}^{(0,2)}=-I^{(0,2)}[f]$.

The threshold matrices are consequently
\begin{equation}
  \begin{aligned}
    D_0&=
    \begin{pmatrix}
      g^{-1}+M_{ff}^{(0)}&M_{fu}^{(0)}\\
      M_{fu}^{(0)}&-\delta m/g_b^2+M_{uu}^{(0)}
    \end{pmatrix},\\
    D_2&=
    \begin{pmatrix}
      M_{ff}^{(2)}&M_{fu}^{(2)}\\
      M_{fu}^{(2)}&M_{uu}^{(2)}+(2\mu g_b^2)^{-1}
    \end{pmatrix}.
  \end{aligned}
  \label{eq:app-mixed-threshold-matrices}
\end{equation}
The term $(2\mu g_b^2)^{-1}$ follows from Eq.~\eqref{eq:bare-inverse-coupling}.
For invertible $D_0$,
\begin{equation}
  D^{-1}(k)=D_0^{-1}
  -D_0^{-1}D_2D_0^{-1}k^2+\mathcal O(k^4).
  \label{eq:app-mixed-matrix-inverse}
\end{equation}
The combinations defined in Eq.~\eqref{eq:mixed-cofactors} satisfy
\begin{equation}
  D_0^{-1}
  \begin{pmatrix}1\\1\end{pmatrix}
  =\frac{1}{\Delta_0}
  \begin{pmatrix}X_v\\X_g\end{pmatrix}.
  \label{eq:app-mixed-cofactor-vector}
\end{equation}
Contracting Eq.~\eqref{eq:app-mixed-matrix-inverse} with the expanded vertices then yields Eq.~\eqref{eq:mixed-A-explicit}.
A threshold pole of $\mathcal K$ can still give a regular ERE with $a^{-1}=0$, whereas a threshold zero of $\mathcal K$ generally requires a Laurent expansion of $\mathcal K^{-1}$.

Removing either interaction recovers the corresponding one-component amplitude in Secs.~\ref{sec:contact} and \ref{sec:bare}.
For a shared profile, $f=u$, the two interactions combine before iteration, and Eq.~\eqref{eq:mixed-kmatrix} reduces exactly to
\begin{equation}
  \mathcal K(k)
  =\frac{u^2(k)}
  {\left[g+\dfrac{g_b^2}{E-m_b}\right]^{-1}+M_{uu}(k^2)}.
  \label{eq:app-mixed-shared-profile-reduction}
\end{equation}
This reduction explicitly demonstrates how the $2\times2$ rescattering matrix collapses to a single effective interaction when $f=u$, yielding the shared-Gaussian amplitude analyzed in Sec.~\ref{subsec:mixed-degeneracy}.

\end{document}